\documentclass[conference,letterpaper]{IEEEtran}
\IEEEoverridecommandlockouts
\usepackage{cite}
\usepackage{amsmath,amssymb,amsfonts}
\usepackage{amsthm}
\usepackage{algorithmic}
\usepackage{algorithm}
\usepackage{graphicx}
\usepackage{textcomp}
\usepackage{booktabs}
\usepackage{multirow}
\usepackage{xcolor}
\usepackage{url}
\usepackage{balance}
\usepackage{placeins}
\usepackage{float}
\newtheorem{lemma}{Lemma}
\let\oldthebibliography\thebibliography
\renewcommand{\thebibliography}[1]{%
  \oldthebibliography{#1}%
  \setlength{\itemsep}{0pt}%
  \setlength{\parsep}{0pt}%
  \setlength{\parskip}{0pt}%
}
\begin{document}
\addtolength{\topmargin}{9pt}
\addtolength{\textheight}{-11pt}
\title{\huge QAHR: QBER-Budgeted Online Routing in Hybrid-QKD Networks
\thanks{The work of Neel Kanth Kundu was supported in part by the National Quantum Mission of India, INSPIRE Faculty Fellowship (Reg. No.: IFA22-ENG 344), ANRF Prime Minister Early Career Research Grant (ANRF/ECRG/2024/000324/ENS), and IIT Delhi's New Faculty Seed Grant.}
\thanks{\copyright~2026 IEEE. Personal use of this material is permitted. Permission from IEEE must be obtained for all other uses, in any current or future media, including reprinting/republishing this material for advertising or promotional purposes, creating new collective works, for resale or redistribution to servers or lists, or reuse of any copyrighted component of this work in other works.}}
\author{
\IEEEauthorblockN{Suvajyoti Biswas\IEEEauthorrefmark{1}, Neel Kanth Kundu\IEEEauthorrefmark{1}, and Pankaj Kumar\IEEEauthorrefmark{2}\IEEEauthorrefmark{3}}\\
\IEEEauthorblockA{\small \IEEEauthorrefmark{1} Indian Institute of Technology Delhi, New Delhi, India}
\IEEEauthorblockA{\small \IEEEauthorrefmark{2}Department of Computer Science and Information Engineering, National Taiwan University of Science and Technology, Taiwan}
\IEEEauthorblockA{\small \IEEEauthorrefmark{3}Department of Information Engineering, Universidad Politécnica Taiwán--Paraguay, Paraguay\\ 
Email: \small jtm252518@iitd.ac.in , \small neelkanth@iitd.ac.in and \small pankajkumar@mail.ntust.edu.tw}
}

\maketitle
\begin{abstract}
Hybrid Quantum Key Distribution (QKD) networks combine trusted-relay
(TR), entanglement-swapping repeater (REP), and optical-bypass (OB)
forwarding actions, so routing must jointly select a physical path and
the forwarding role of each intermediate node under end-to-end Quantum
Bit Error Rate (QBER) and module constraints. Existing approaches either
optimize trust placement offline or route online under a fixed trust model, even
though residual QBER headroom must be part of the routing state rather
than a post-hoc feasibility check.
We formulate this as the Joint Routing and Trust Assignment (JRTA)
problem and propose QBER-budgeted Adaptive Hybrid Routing (QAHR), an
expanded-state online algorithm that tracks residual QBER headroom,
bottleneck secret-key rate (SKR), and module usage during search while
jointly evaluating TR, REP, and OB actions. Across four topologies, QAHR consistently improves request
acceptance over the evaluated baselines. On a 49-node grid, QAHR
raises acceptance from 23\% to 88\%, sustains 83.2\% with only 2
modules/node, matches exhaustive enumeration on all 24 tractable
single-request instances, and averages 42\,ms per decision. These results support real-time hybrid-QKD network control within the modeled operating conditions.
\end{abstract}
\begin{IEEEkeywords}
Quantum key distribution, routing, network control, QBER, trusted relay, hybrid-QKD networks
\end{IEEEkeywords}
\section{Introduction}
As metropolitan Quantum Key Distribution (QKD) deployments move beyond point-to-point links, routing becomes a central systems problem. In a hybrid-QKD network, an intermediate node on a multi-hop path may act as a \emph{trusted relay} (TR), an \emph{entanglement-swapping repeater} (REP), or an \emph{optical-bypass} (OB) node~\cite{zhang2024,akhtar2023}. Large trusted-relay QKD deployments, including the Vienna Secure Communication based on Quantum Cryptography (SECOQC) deployment~\cite{peev2009} and the Beijing-to-Shanghai backbone~\cite{cao2022}, demonstrate the operational relevance of multi-hop QKD; hybridizing trusted relays with repeater and optical-bypass actions raises a distinct online network-control problem. Recent surveys identify routing in QKD networks as an important open challenge~\cite{kumar2026quantum}.

A key operational constraint in such networks is the end-to-end Quantum Bit Error Rate (QBER) budget. The generated key remains secure only when QBER stays below approximately 11\%~\cite{shor2000}, so operators typically impose a tighter working budget $Q_{\max}$ (e.g., 8\%) to maintain margin. This budget is consumed hop by hop as quantum states decohere in transmission. When routing decisions ignore it or check it only after fixing a path then key-distribution requests are rejected because accumulated QBER exceeds the limit, QKD modules are exhausted, or Bell-State Measurement (BSM) failures render the path infeasible.

The central difficulty is that forwarding decisions are coupled. A trusted-relay insertion finalizes the current segment and starts a fresh one, yielding the highest secret-key rate (SKR) per segment at the cost of two QKD modules and trust exposure~\cite{salvail2010}. An entanglement-swapping repeater avoids that module cost but lets noise accumulate hop by hop. An optical-bypass transit incurs neither modules nor trust exposure, yet adds insertion loss. Since each action trades off QBER consumption, module cost, and trust exposure differently, the optimal choice at any given hop depends on how much QBER headroom and how many modules remain for the downstream path, so residual QBER headroom must be part of the routing state rather than a post-hoc check.

Prior work falls into three broad groups. Deployment-oriented formulations such as~\cite{zhang2024} optimize a fixed hybrid-QKD configuration via mixed-integer programming, but do not perform online per-request trust-action assignment. Physical-layer and queueing models such as~\cite{amer2020,akhtar2023,sinha2018} capture hop-by-hop QBER or throughput behavior, but assume a fixed forwarding model: Amer~\cite{amer2020} develops the E91 QBER model that we use, while the trusted-node routing model in~\cite{akhtar2023} restricts every node to trusted forwarding. Hybrid-trust heuristics such as Chen~et~al.~\cite{chen2023} and Kong~\cite{kong2024} consider candidate-path selection or relay minimization, but they do not jointly reason about residual QBER headroom, module budgets, and per-hop action choice during route search. Classical constrained shortest-path methods such as Lagrangian-relaxation based routing, including LARAC~\cite{juttner2001}, address additive side constraints on a fixed graph, but they do not model trust-relay boundaries that reset the QBER accumulator. We build on established QKD security and device models~\cite{ekert1991,shor2000,scarani2009,xu2020} and related quantum-network studies on end-to-end entanglement fidelity and multi-node teleportation~\cite{kumar2025fidelity,ikken2025teleport}; our focus is the online network-control problem of jointly selecting a path and per-hop trust actions under a global QBER budget and heterogeneous node capabilities.

Our main contributions are as follows:
\begin{enumerate}
  \item We formulate Joint Routing and Trust Assignment (JRTA) for hybrid-QKD networks with QBER, module, and capability constraints, and prove NP-hardness of its repeater-only QBER-constrained shortest-path subproblem.
  \item We propose QAHR, an expanded-state Dijkstra-style algorithm that jointly selects the physical path and per-hop trusted-relay (TR), repeater (REP), and optical-bypass (OB) actions by tracking residual QBER headroom, bottleneck SKR, and module usage during search.
  \item We support the design with a transformed-noise analysis that yields a simple relay-placement insight for heterogeneous links and with evaluations on four topologies, where QAHR consistently improves acceptance over the evaluated baselines, matches exhaustive enumeration on all 24 tractable single-request instances, and averages 42\,ms per decision on the 49-node grid.
\end{enumerate}

\section{System Model and Problem Formulation}

\begin{figure}[t]
\centering
\includegraphics[width=0.8\columnwidth]{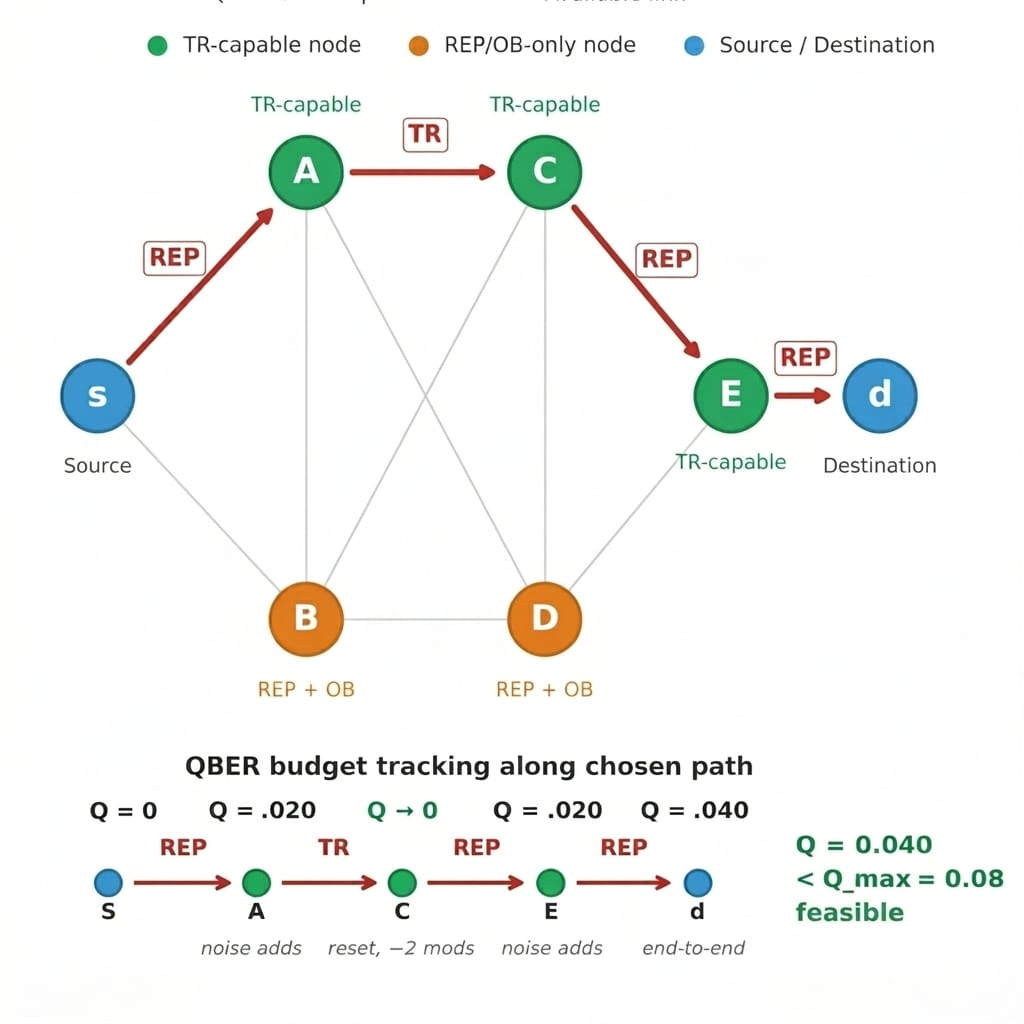}
\caption{Hybrid-QKD network architecture. TR, REP, and OB denote trusted relay, repeater, and optical bypass, respectively. Green nodes are TR-capable; orange nodes support REP/OB only. On path $s{\to}A{\to}C{\to}E{\to}d$ (red), QAHR uses REP on $s{\to}A$, inserts a TR boundary at $A$ before $A{\to}C$, and then uses REP on $C{\to}E$ and $E{\to}d$, subject to node capability and residual QBER headroom.}\label{fig:sysmodel}
\end{figure}

Fig.~\ref{fig:sysmodel} illustrates the network architecture. We model a QKD network as a graph $\mathcal{G}(V,E)$ where each node $v \in V$ has capability flags (trusted-relay capable, bypass capable) and a QKD module budget $M_v$. Each link $e \in E$ has decoherence parameter $D_e$, classical capacity $\gamma_e$ (in key-slots per time slot), key generation rate $\eta_e$, BSM success probability $B_e$, and optical-bypass QBER penalty $\Delta_{\mathrm{OB}}(e)$. Following the E91 key-rate and QBER-accumulation models established in~\cite{ekert1991,amer2020} and later used in entanglement-routing studies~\cite{kumar2025entanglement}, we compute secret-key rate as $r(Q)=1-2h_2(Q)$ where $h_2$ is the binary entropy function, and update per-hop QBER via
\begin{equation}
Q_{\text{new}} = Q_{\text{acc}} + D_e/2 - Q_{\text{acc}} \cdot D_e
\label{eq:qber_update}
\end{equation}
for each repeater hop. Positive key generation requires $Q < 0.11$~\cite{shor2000,scarani2009}.

\begin{lemma}[Additive Noise Coordinate]\label{lem:additive}
Define $z(Q) = -\ln(1-2Q)$ and $w_e = -\ln(1-D_e)$. Then the repeater-hop update in~\eqref{eq:qber_update} is equivalent to
\begin{equation*}
z_{\text{new}} = z_{\text{acc}} + w_e.
\end{equation*}
Thus, the QBER constraint $Q \leq Q_{\max}$ is equivalently an additive budget constraint $z \leq z_{\max} := -\ln(1 - 2Q_{\max})$.
\end{lemma}

\begin{proof}
From~\eqref{eq:qber_update}, $(1-2Q_{\text{new}}) = (1-2Q_{\text{acc}})(1-D_e)$. Taking $-\ln(\cdot)$ of both sides yields $z_{\text{new}} = z_{\text{acc}} + w_e$. Monotonicity of $-\ln(\cdot)$ preserves the inequality direction.
\end{proof}

Three forwarding actions are available at each hop, subject to node capability: (i)~\textit{Trusted Relay}~(TR): finalizes the current segment and starts a fresh one at the cost of two QKD modules and trust exposure~\cite{salvail2010}; (ii)~\textit{Repeater}~(REP): entanglement swapping with stochastic BSM success probability $B_e$; (iii)~\textit{Optical Bypass}~(OB): transit without trust insertion, incurring bypass-specific loss.

\enlargethispage{-4pt}
 Let $A(t)$ and $A_{\text{acc}}(t)$ denote arriving and served requests at slot~$t$. Over $T$ slots, the \emph{acceptance ratio} is
\begin{equation}
\rho_{\text{acc}}(T) = \sum\nolimits_{t=1}^{T} A_{\text{acc}}(t) \Big/ \sum\nolimits_{t=1}^{T} A(t).
\label{eq:acceptance}
\end{equation}
The objective is long-run request acceptance under QBER, module, key-availability, and capacity constraints; QAHR is an online per-request policy for this objective, and normalized SKR is reported only as a secondary quality metric among admitted requests.
Because each forwarding action consumes QBER headroom and module budget differently, the per-hop choice at any node is coupled to downstream decisions on the same path and, through shared module pools, to decisions on other paths in the same time slot. A routing algorithm must therefore jointly select a physical path and a feasible sequence of forwarding roles that respect all resource constraints end-to-end. We now state this problem formally.

\textbf{JRTA.}
Given a hybrid-QKD network $\mathcal{G}(V,E)$ with per-node capability flags, module budgets $\{M_v\}$, per-link parameters $(D_e, \gamma_e, \eta_e, B_e, \Delta_{\mathrm{OB}}(e))$, a QBER budget $Q_{\max}<0.11$, and a stream of source-to-destination requests $\{\, (s_t, d_t) \mid t = 1, \ldots, T \,\}$, the Joint Routing and Trust Assignment problem is to compute, for each request, a path $P_t$ and per-hop decisions $\delta_{t,i} \in \{\text{TR},\text{REP},\text{OB}\}$ that maximize the long-run acceptance ratio $\rho_{\text{acc}}(T)$ in~\eqref{eq:acceptance}, subject to per-request QBER, module, key-availability, and capacity constraints. Trust decisions consume modules and QBER headroom, coupling hops within a request and across the request stream.

\textbf{Theorem~1} (JRTA Routing-Subproblem Hardness). \textit{Even the repeater-only single-request QBER-constrained shortest-path subproblem is NP-hard.}

\textit{Proof.} We reduce from the Weight-Constrained Shortest Path (WCSP) problem~\cite{garey1979}. Given a WCSP instance with edge costs $\{c_e\}$, weights $\{w_e\}$, and budget $W$, construct a repeater-only JRTA routing instance by setting $D_e = 1 - e^{-w_e}$, $Q_{\max} = (1 - e^{-W})/2$, $B_e=1$ on every edge, and all non-QBER constraints to be nonbinding. By Lemma~\ref{lem:additive}, the end-to-end transformed noise is $z_P = \sum_{e \in P} w_e$, so $Q_P \leq Q_{\max}$ iff $\sum_{e \in P} w_e \leq W$. Setting routing costs equal to $c_e$ completes the reduction. Therefore, solving the minimum-cost feasible-path subproblem in JRTA would solve WCSP, so this JRTA routing subproblem is NP-hard because WCSP is NP-hard. \hfill$\square$

This hardness result motivates an efficient online heuristic rather than an exact per-request solver. QAHR follows this direction by encoding residual QBER headroom and module state into the routing search space, enabling constraint-aware route discovery in a single Dijkstra-like pass rather than a two-phase path-then-assign strategy.

\section{QAHR Algorithm}

QAHR is an online routing policy for arriving QKD requests. It treats residual QBER headroom as part of the routing state, runs a Dijkstra-like search over expanded states $(\text{node}, \text{QBER}_{\text{bin}}, \text{SKR}_{\text{bin}}, \text{modules})$, evaluates trusted-relay (TR), repeater (REP), and optical-bypass (OB) actions at every hop, and prunes any successor that violates the QBER or module budget. For each arriving request, QAHR returns the minimum-cost feasible expanded-state path as an online surrogate for maximizing~\eqref{eq:acceptance}.

Unlike classical constrained shortest-path methods such as LARAC~\cite{juttner2001}, which handle additive side-constraints on a fixed graph, QAHR faces two structural differences. First, trust-relay insertions reset the QBER accumulator, creating segment-wise bottleneck objectives rather than a single additive constraint. Second, the action space at each hop is a per-node decision variable, not a fixed edge weight. The expanded-state formulation handles both by making segment boundaries and action choices part of the search state itself.

\subsection{Expanded State}

Each expanded label is a tuple $\sigma=(v,q_b,r_b,m,Q,R)$,
where $v$ is the current node, $q_b \in \{0,\ldots,N_Q{-}1\}$
is the discretized QBER bucket, $r_b \in \{0,\ldots,N_R\}$
is the discretized bottleneck-SKR bucket, $m$ tracks total modules
consumed along the route, and $(Q,R)$ store the exact continuous
QBER and SKR values used for all successor computations and feasibility
tests. Let $M_v^{\mathrm{free}}$ denote the free module count at
node~$v$ in the current slot. The operative module constraint is local:
each TR action at node~$v$ requires $M_v^{\mathrm{free}} \geq 2$,
checked during successor generation. To bound the state space, the
algorithm also enforces $m' \leq M_{\max}$, where $M_{\max}$ is a
coarse upper bound on total modules available along candidate paths
(in Sec.~\ref{sec:setup}, $M_{\max} = 3 \times 4 = 12$ for the longest
grid paths with three TR-capable nodes at 4~modules each).

We partition $[0,Q_{\max}]$ into $N_Q$ equally spaced QBER buckets and
$[0,1]$ into $N_R$ SKR buckets, using
$q_b = \min(N_Q{-}1,\,\lfloor Q N_Q/Q_{\max}\rfloor)$ and
$r_b = \min(N_R,\,\lfloor R N_R\rfloor)$. The buckets are used only
for indexing and pruning; the continuous labels $(Q,R)$ are carried
through the search. Therefore, a path is never accepted because of
rounded-down QBER. Binning bounds memory and can approximate the
continuous search, but feasibility checks use exact $Q$ and $R$.

\textbf{Why expanded-state search.} Feasibility is path-dependent: a locally attractive edge can exhaust the residual QBER or module budget for downstream hops. The $r_b$ term preserves bottleneck-SKR differences across segment histories. Greedy-Hybrid fixes the path first then assigns trust; QAHR makes feasibility part of the search itself.

\subsection{Transition Logic}

Given a current label $\sigma=(v,q_b,r_b,m,Q,R)$, each action induces a different successor on outgoing link $e=(v,u)$ with decoherence $D_e$.

\textit{Trusted Relay (TR):} Finalizes the current segment;
worst-segment SKR is updated; a fresh segment begins:
\[
Q' = D_e/2,\quad R' = \min\{R,\, r(Q)\},\quad m' = m+2.
\]
Gated on the node being TR-capable with at least two free modules.

\textit{Repeater (REP):} QBER accumulates via~\eqref{eq:qber_update}.
After routing, the simulator applies stochastic BSM success probability $B_e$ to determine whether each repeater hop succeeds:
\[
Q' = Q + D_e/2 - Q \cdot D_e,\quad R' = R,\quad m' = m.
\]

\textit{Optical Bypass (OB):} Incurs bypass-specific QBER penalty
$\Delta_{\mathrm{OB}}(e)$ without module consumption:
\[
Q' = Q + \Delta_{\mathrm{OB}}(e),\quad R' = R,\quad m' = m.
\]

A successor is admitted only if $Q' \leq Q_{\max}$ and $m' \leq M_{\max}$.

\subsection{Edge Cost and Congestion Terms}

The edge weight combines the virtual-queue congestion term from~\cite{akhtar2023} with QBER and module terms:
\begin{equation}
W_e(t) = \underbrace{\tilde{X}_e(t)+\tilde{Y}_e(t)}_{\text{queue congestion}}
        + \underbrace{\alpha \cdot Q'(\delta)}_{\text{QBER cost}}
        + \underbrace{\beta \cdot c_{\mathrm{module}}(\delta)}_{\text{module cost}}
\label{eq:cost}
\end{equation}
where $\tilde{X}_e(t)$ and $\tilde{Y}_e(t)$ are the virtual queues from~\cite{akhtar2023} on link $e$, and $Q'(\delta)$ is the successor QBER induced by action $\delta$. We use $\alpha=1/Q_{\max}$ and $\beta=1/\gamma_{\max}$ as fixed normalizations rather than tuned parameters: $\alpha$ maps feasible QBER values to $[0,1]$, while $\beta$ scales the TR module cost by network capacity. We set $c_{\mathrm{module}}(\mathrm{TR})=2$ and $c_{\mathrm{module}}(\mathrm{REP})= c_{\mathrm{module}}(\mathrm{OB})=0$. Varying these weights can change the ranking of feasible labels, but not the hard QBER/module feasibility tests; a dedicated sensitivity sweep is left for future work. These virtual queues track key
supply-demand and capacity imbalances per~\cite{akhtar2023,sinha2018}.
QAHR accumulates this cost over the expanded-state path; the
minimum-cost destination-reaching state is returned, implementing
Dijkstra on the expanded graph. Between slots, the queues $\tilde{X}_e, \tilde{Y}_e$ grow on overloaded links per~\cite{akhtar2023}, biasing future routes away from congested links and thereby improving $\rho_{\text{acc}}$ over time. In the evaluated policy, $B_e$ is handled as a post-routing stochastic admission event applied identically to all policies; it is not included in~\eqref{eq:cost}, which isolates the QBER, module, and congestion effects of expanded-state routing.

\begin{algorithm}[t]
\caption{QAHR Routing}\label{alg:qahr}
\begin{algorithmic}[1]
\REQUIRE{} Network $\mathcal{G}$, $s$, $d$, $Q_{\max}$, $M_{\max}$, $\{M_v^{\mathrm{free}}\}$, $N_Q$, $N_R$
\STATE{} Initialize priority queue with $\sigma_0=(s,0,N_R,0,0,1)$, cost $0$
\WHILE{PQ not empty}
  \STATE{} Pop min-cost label $(v,q_b,r_b,m,Q,R)$, cost $C$
  \IF{$v = d$}
    \STATE{} $R \leftarrow \min\{R, r(Q)\}$
    \RETURN{} path, decisions $\delta_{t,i}$, SKR $R$
  \ENDIF{}
  \FOR{each neighbor $u$ of $v$ via link $e=(v,u)$}
    \FOR{each $\delta \in \{\mathrm{TR},\mathrm{REP},\mathrm{OB}\}$}
      \IF{$\delta=\mathrm{TR}$}
        \IF{$v$ not TR-capable or $M_v^{\mathrm{free}} < 2$}
          \STATE{} \textbf{continue}
        \ENDIF{}
        \STATE{} $Q' \leftarrow D_e/2$;
                 $R' \leftarrow \min\{R,r(Q)\}$;
                 $m' \leftarrow m+2$
      \ELSIF{$\delta=\mathrm{REP}$}
        \STATE{} $Q' \leftarrow Q+D_e/2-QD_e$;
                 $R' \leftarrow R$;
                 $m' \leftarrow m$
      \ELSIF{$\delta=\mathrm{OB}$}
        \IF{$v$ not bypass-capable}
          \STATE{} \textbf{continue}
        \ENDIF{}
        \STATE{} $Q' \leftarrow Q+\Delta_{\mathrm{OB}}(e)$;
                 $R' \leftarrow R$;
                 $m' \leftarrow m$
      \ENDIF{}
      \IF{$Q' \leq Q_{\max}$ \AND{} $m' \leq M_{\max}$}
        \STATE{} $c_{\mathrm{step}} \leftarrow \tilde{X}_e+\tilde{Y}_e
                 +\alpha Q' + \beta c_{\mathrm{module}}(\delta)$
                 \hfill $\triangleright$ Eq.~\eqref{eq:cost}
        \STATE{} $q'_b \leftarrow \min(N_Q{-}1,\lfloor Q'N_Q/Q_{\max}\rfloor)$;
                 $r'_b \leftarrow \min(N_R,\lfloor R'N_R\rfloor)$
        \STATE{} Push $(u,q'_b,r'_b,m',Q',R')$ with cost $C+c_{\mathrm{step}}$
      \ENDIF{}
    \ENDFOR{}
  \ENDFOR{}
\ENDWHILE{}
\end{algorithmic}
\end{algorithm}

\subsection{Dominance Pruning and Complexity}

Because multiple expanded labels may reach the same physical node,
QAHR prunes dominated labels using exact continuous values. A label
$\sigma_1=(v,q_{b,1},r_{b,1},m_1,Q_1,R_1)$ \emph{dominates}
$\sigma_2=(v,q_{b,2},r_{b,2},m_2,Q_2,R_2)$ if $Q_1 \leq Q_2$,
$R_1 \geq R_2$, and $m_1 \leq m_2$ with no higher accumulated path
cost. Only non-dominated labels remain in the priority queue. Within a
bucket, keeping the lowest-cost non-dominated exact label gives the
optimum of the discretized expanded-state graph; since feasibility is
checked with exact $Q$, pruning cannot accept a path that violates the
original QBER budget.

\begin{lemma}[Dominance Correctness]\label{lem:dominance}
If $\sigma_1$ dominates $\sigma_2$ at the same node~$v$ with no higher
accumulated path cost, then any feasible extension of $\sigma_2$ to the
destination is also feasible from $\sigma_1$ with equal or better QBER,
SKR, module usage, and path cost. Hence discarding $\sigma_2$ preserves
optimality in the discretized expanded-state graph.
\end{lemma}

\begin{proof}
Any successor of $\sigma_2$ via action $\delta$ on link $(v,u)$ yields
$(Q'_2,R'_2,m'_2)$. Since $Q_1 \leq Q_2$, the same action from
$\sigma_1$ yields $Q'_1 \leq Q'_2$ by monotonicity of~\eqref{eq:qber_update}
in $Q_{\text{acc}}$; TR reset and OB addition preserve the same ordering.
Also $R'_1 \geq R'_2$ because $R_1 \geq R_2$ and $\min$ preserves order,
and $m'_1 \leq m'_2$. Feasibility and cost dominance propagate
inductively to the destination.
\end{proof}

The bucketed state space is $O(|V|N_Q(N_R+1)M_{\max})$, with
worst-case time
$O(|E|N_Q(N_R+1)M_{\max}\log(|V|N_Q(N_R+1)M_{\max}))$.
Finer $N_Q,N_R$ retain more route histories at higher memory/runtime
cost, while coarser bins may alter route selection; exact $(Q,R)$
checks still enforce feasibility. In practice, QAHR caps the retained
state set at 50{,}000 on the $7{\times}7$ grid.

\section{Relay-Placement Insight}\label{sec:relay}

Lemma~\ref{lem:additive} also yields a simple relay-placement insight for a fixed path with heterogeneous links: the limiting segment is the one with the largest transformed-noise mass.

\textbf{Theorem~2} (Noise-Balancing Criterion). \textit{Consider a fixed path partitioned into $k{+}1$ segments by $k$ trusted relay insertions. Define}
\begin{equation}
Z_i := \sum_{e \in S_i} w_e, \quad w_e := -\ln(1 - D_e). \label{eq:Zi}
\end{equation}
\textit{for segment $S_i$. Then}
\begin{equation}
Q_i = \frac{1 - e^{-Z_i}}{2}, \label{eq:Qi}
\end{equation}
\textit{the bottleneck end-to-end SKR is}
\begin{equation}
R = \min_{1 \leq i \leq k+1} r(Q_i), \label{eq:R}
\end{equation}
\textit{and maximizing $R$ is equivalent to minimizing $\max_i Z_i$. For homogeneous links ($w_e = w$ for all $e$), this reduces to equal-hop balancing: $n_i \in \{\lfloor n/(k{+}1)\rfloor, \lceil n/(k{+}1)\rceil\}$.}

\textit{Proof.} Since $Q_i = (1 - e^{-Z_i})/2$ is strictly increasing in $Z_i$ and $r(Q)$ is strictly decreasing in $Q$, the composite $r((1 - e^{-Z_i})/2)$ is strictly decreasing in~$Z_i$. Hence $R = \min_i r(Q_i)$ is maximized when $\max_i Z_i$ is minimized. \hfill$\square$

\textit{Interpretation.} On a fixed path, relay locations should equalize cumulative transformed noise across segments as much as possible. Unlike the homogeneous special case, this means balancing noise mass rather than raw hop count: low-noise regions can absorb more hops than high-noise ones.

\begin{table}[t]
\centering
\caption{Noise-Balanced Relay Placement Validation (8-Hop Heterogeneous Chain, $w_e \in \{0.02, 0.03, 0.04, 0.05\}$). The first three rows use at most one relay insertion; the QAHR-adaptive row is a separate multi-relay reference.}\label{tab:balanced}
\small
\setlength{\tabcolsep}{3pt}
\resizebox{\columnwidth}{!}{%
\begin{tabular}{lccccc}
\toprule
\textbf{Configuration} & \textbf{Split} & $\max Z_i$ & \textbf{QBER} & \textbf{SKR} & \textbf{Mod.} \\
\midrule
No relay            & 8           & 0.280 & 12.2\% & infeas. & 0 \\
Equal-hop (4+4)      & 4+4         & 0.180 &  8.2\% & 0.179 & 2 \\
Noise-balanced (5+3) & 5+3         & 0.140 &  6.5\% & 0.304 & 2 \\
QAHR adaptive        & 1+2+2+2+1   & 0.090 &  4.3\% & 0.488 & 8 \\
\bottomrule
\end{tabular}%
}
\end{table}

Table~\ref{tab:balanced} illustrates Theorem~2 on a heterogeneous 8-hop chain with link noises $w_e \in \{0.02, 0.03, 0.04, 0.05\}$. The first three rows compare configurations with at most one relay insertion; within that shared relay budget, noise-balanced placement (5+3) outperforms equal-hop placement (4+4). The QAHR-adaptive row is included separately as a reference showing what the full online policy selects when additional relays are available.

\section{Performance Evaluation}
\subsection{Simulation Setup}\label{sec:setup}

We evaluate on a $7\times 7$ grid with 1\,km nearest-neighbor spacing. For these grid simulations, every link uses fixed decoherence $D=0.04$ and BSM success probability $B=0.85$, both within the ranges established in~\cite{amer2020} (Table~I therein), so distance is reflected through hop count rather than an explicit $D(L)$ law. Each node has 4 QKD modules. The QBER budget is $Q_{\max}=0.08$, providing an operational margin below the ${\sim}11\%$ secrecy threshold~\cite{shor2000,scarani2009}. Link capacity is $\gamma=10$ key-slots per time slot, and the key generation rate is $\eta=1.5$. These are normalized queueing units following~\cite{akhtar2023}; they represent relative key supply and service demand rather than raw bit/s. Each node is independently TR-capable with probability 0.4; all nodes support REP and OB.\@ We set $N_Q=80$ QBER discretization bins ($N_R=50$ SKR bins). Key pooling is disabled (Quantum Key Pool (QKP) capacity${}=0$) so that routing decisions reflect real-time trust assignments; modules are held for 5 slots after admission before release. All strategies run under identical slot-level stochastic simulation (10{,}000 slots, 10 seeds, Poisson arrivals).\@ The main comparison uses source--destination pairs with shortest-path distance at least 4 hops, where path and trust decisions interact most strongly; Table~\ref{tab:minhops} reports sensitivity to this request-pair filter.

\begin{table}[t]
\centering
\caption{Acceptance Under Different Minimum Source--Destination Hop Filters on the $7{\times}7$ Grid ($D{=}0.04$, $\lambda{=}2.0$, 4 modules/node, 10 seeds, 10{,}000 slots)}\label{tab:minhops}
\footnotesize
\setlength{\tabcolsep}{3pt}
\resizebox{\columnwidth}{!}{%
\begin{tabular}{lcccc}
\toprule
\textbf{Min. S--D hops} & \textbf{Chen-KSP} & \textbf{Kong-MinRelay} & \textbf{Greedy-Hybrid} & \textbf{QAHR} \\
\midrule
1 & 30.2\% & 21.1\% & 34.3\% & \textbf{91.3\%} \\
2 & 26.9\% & 17.6\% & 31.0\% & \textbf{90.7\%} \\
4 & 16.7\% & 10.5\% & 22.6\% & \textbf{88.0\%} \\
\bottomrule
\end{tabular}%
}
\end{table}

Table~\ref{tab:minhops} shows that QAHR achieves 91.3\% acceptance even with no hop filter, versus 34.3\% for Greedy-Hybrid, 30.2\% for Chen-KSP, and 21.1\% for Kong-MinRelay. Its advantage increases on longer paths, where QBER and module decisions are more tightly coupled and path-first baselines more often lose feasibility. On the $49$-node grid, the retained label set remains within the 50{,}000-label cap; QAHR averages 42\,ms per decision (95th percentile: 172\,ms).

\subsection{Baselines}\label{sec:baselines}

We compare QAHR against two prior hybrid routing baselines and one ablation baseline.

\textbf{Chen-KSP}~\cite{chen2023}: the K-shortest-path variant of Chen~et~al., using candidate-path selection followed by greedy trust assignment; \textbf{Kong-MinRelay}~\cite{kong2024}: minimum-trusted-relay shortest-path placement that minimizes inserted relays without explicit QBER or module budgeting; and \textbf{Greedy-Hybrid}: the same local cost function as QAHR, but with standard Dijkstra on the physical graph followed by greedy trust assignment, isolating the value of QAHR's expanded-state search.

\subsection{Main Result on $7{\times}7$ Grid}

\begin{table}[t]
\centering
\caption{Acceptance, QBER, and Module Use Under Identical Simulation ($7{\times}7$ Grid, $D{=}0.04$, $\lambda{=}2.0$, $Q_{\max}{=}8\%$, 10 Seeds, 10{,}000 Slots). CI$_{95}$ denotes a 95\% confidence interval.}\label{tab:main}
\small
\setlength{\tabcolsep}{3pt}
\resizebox{\columnwidth}{!}{%
\begin{tabular}{lccc}
\toprule
\textbf{Policy} & \textbf{Acceptance $\pm$ CI$_{95}$} & \textbf{QBER} & \textbf{Modules/path} \\
\midrule
Chen-KSP~\cite{chen2023}      & 17\% $\pm$ 0.7\% & 7.5\% & 1.0 \\
Kong-MinRelay~\cite{kong2024} & 11\% $\pm$ 0.4\% & 7.1\% & 1.6 \\
Greedy-Hybrid                 & 23\% $\pm$ 0.2\% & 4.4\% & 2.1 \\
\textbf{QAHR }          & \textbf{88\% $\pm$ 0.5\%} & 4.8\% & 3.7 \\
\bottomrule
\end{tabular}%
}
\end{table}

\begin{figure}[t]
\centering
\includegraphics[width=\columnwidth]{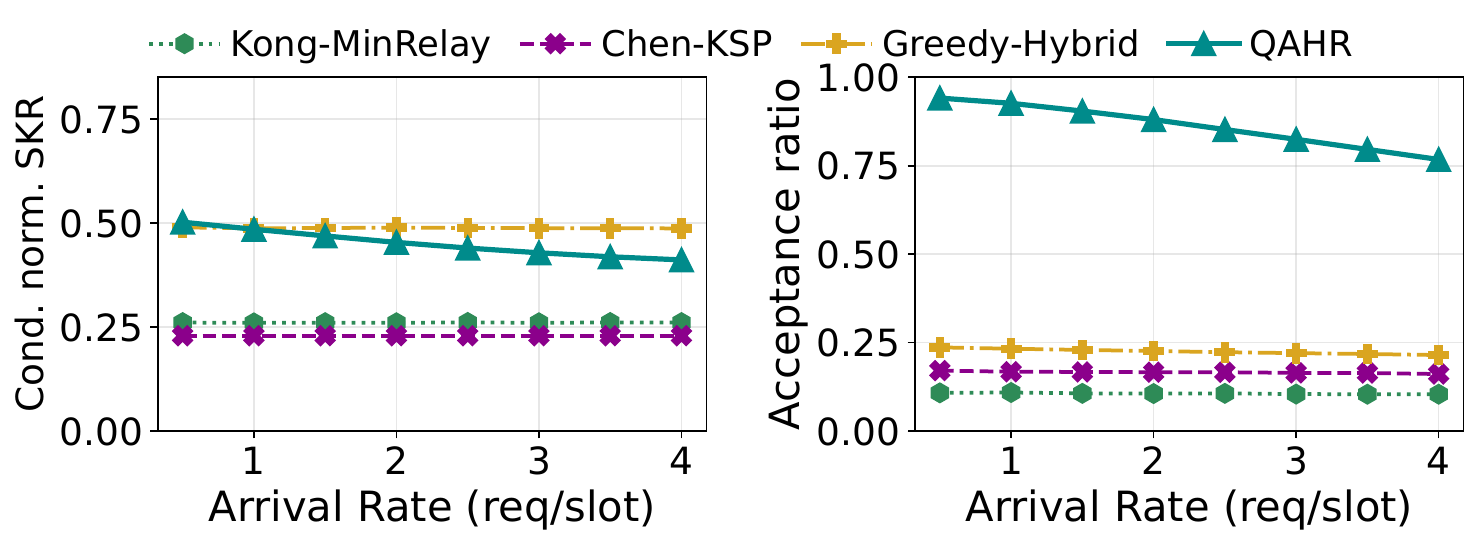}
\caption{Traffic-load sensitivity: conditional admitted-request normalized SKR (left) and request acceptance ratio (right) versus arrival rate on the $7{\times}7$ grid ($D{=}0.04$, 4 modules/node, $Q_{\max}{=}8\%$). Results are averaged over 10 seeds and 10{,}000 slots.}\label{fig:arrival}
\end{figure}
Table~\ref{tab:main} reports the primary comparison under identical simulation settings. QAHR achieves 88\% acceptance ($\pm$0.5\%), compared with 23\% ($\pm$0.2\%) for Greedy-Hybrid, 17\% ($\pm$0.7\%) for Chen-KSP, and 11\% ($\pm$0.4\%) for Kong-MinRelay. Because Greedy-Hybrid uses the same local cost function as QAHR, the $3.9\times$ gap isolates the benefit of joint expanded-state search rather than cost-function tuning. QAHR's average admitted-request QBER is 4.8\%, comfortably below the 8\% budget, so the gain comes from using available headroom effectively while preserving feasibility. 

Fig.~\ref{fig:arrival} shows that QAHR's conditional
admitted-request normalized SKR decreases moderately
with load, while its acceptance degrades gracefully
from 94\% at low load to 77\% at $\lambda=4.0$; all
baselines remain below 24\%. Greedy-Hybrid's higher
conditional SKR reflects a selection effect: it admits
fewer, easier requests, whereas QAHR admits a broader set.

\subsection{Exhaustive Enumeration on Tractable Instances}

We compare QAHR against exhaustive enumeration, which obtains the true single-request optimum of all simple paths and feasible per-hop trust assignments under the same feasibility model, on 24 small instances (grids, diamond, chains up to 12 hops) with heterogeneous parameters. Across all 24 tractable instances (13 standard and 11 stress), QAHR matches exhaustive enumeration in 24/24 cases, with 0.0\% mean and worst-case gap. Greedy-Hybrid matches 0/24, with a 62.3\% mean gap and 100\% worst-case gap.

These enumeration-match results indicate that QAHR's gain is structural rather than merely average-case on tractable single-request instances. They do not imply global optimality for the full online multi-request JRTA problem.

\subsection{Robustness}

\begin{table}[H]
\centering
\caption{Module-Budget Sensitivity on the $7{\times}7$ Grid ($D{=}0.04$, $\lambda{=}2.0$, $Q_{\max}{=}8\%$). Entries are request acceptance ratios; the last row reports QAHR's gain over the strongest baseline.}\label{tab:modules}
\footnotesize
\setlength{\tabcolsep}{3pt}
\resizebox{\columnwidth}{!}{%
\begin{tabular}{lcccc}
\toprule
\textbf{Policy} & \textbf{2 modules/node} & \textbf{3 modules/node} & \textbf{4 modules/node} & \textbf{6 modules/node} \\
\midrule
Kong-MinRelay & 10.5\% & 10.5\% & 10.5\% & 10.5\% \\
Chen-KSP & 16.7\% & 16.7\% & 16.7\% & 16.7\% \\
Greedy-Hybrid & 22.5\% & 22.5\% & 22.6\% & 22.6\% \\
\textbf{QAHR} & \textbf{83.2\%} & \textbf{82.9\%} & \textbf{88.0\%} & \textbf{89.0\%} \\
QAHR gain & 3.70$\times$ & 3.68$\times$ & 3.89$\times$ & 3.94$\times$ \\
\bottomrule
\end{tabular}%
}
\end{table}

\begin{figure}[t]
\centering
\includegraphics[width=\columnwidth]{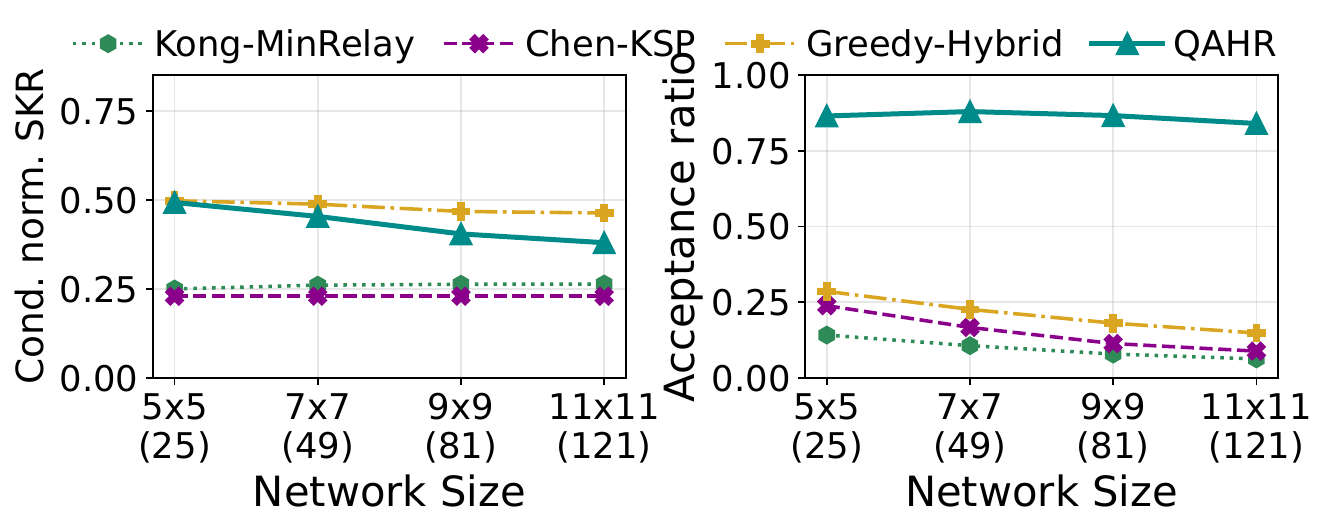}
\caption{Network-size sensitivity: conditional admitted-request normalized SKR (left) and request acceptance ratio (right) versus square-grid size. We fix $D{=}0.04$, 4 modules per node, TR-capable fraction $=0.4$, and min-hops $=4$, and scale the offered load as $\lambda_N = 2.0|V|/49$. Results are averaged over 10 seeds and 10{,}000 slots.}\label{fig:scalability}
\end{figure}

Table~\ref{tab:modules} shows that QAHR remains $3.7$--$3.9\times$ ahead of the strongest baseline across 2--6 modules/node, indicating that the acceptance gain comes from better decisions rather than extra relay resources. Fig.~\ref{fig:scalability} shows that this advantage persists with network size.\@ For weaker baselines, harder long-distance requests are often rejected, which primarily depresses the right panel of Fig.~\ref{fig:scalability}, while the conditional SKR of the surviving admitted requests in the left panel remains relatively stable.

\FloatBarrier
\begin{table}[H]
\centering
\caption{Distance-Aware and Beyond-Grid Validation. Acceptance values are reported under topology-specific simulations.}\label{tab:beyond}
\footnotesize
\setlength{\tabcolsep}{3pt}
\resizebox{\columnwidth}{!}{%
\begin{tabular}{lccc}
\toprule
\textbf{Scenario} & \textbf{QAHR} & \textbf{Best baseline} & \textbf{Gain} \\
\midrule
Distance-aware $7\times7$ grid & $64.8\% \pm 4.2\%$ & $14.5\% \pm 1.0\%$ (Greedy) & 4.47$\times$ \\
14-node heterogeneous & 74\% & 50\% (Greedy) & 1.48$\times$ \\
6-node SECOQC Vienna & 57\% & 50\% (Chen-KSP) & 1.14$\times$ \\
150-node random graph & 62\% & 39\% (Chen-KSP) & 1.59$\times$ \\
\bottomrule
\end{tabular}%
}
\end{table}

To test whether QAHR's gains persist beyond the fixed-parameter grid, we also evaluate a distance-aware grid and three non-grid settings. Table~\ref{tab:beyond} summarizes these results. QAHR remains the best-performing policy in all cases; the gain is naturally narrower on the small 6-node SECOQC topology because it offers fewer alternate paths and trust-action combinations.

\balance
\section{Conclusion}

We study online routing for hybrid-QKD networks under end-to-end QBER and module constraints and propose QAHR, an expanded-state policy that makes trust-placement decisions during path discovery. QAHR improves acceptance by $3.9\times$ on the 49-node grid (88\% vs.\ 23\%), remains at 83.2\% with 2 modules/node, matches exhaustive enumeration on all 24 tractable single-request instances, and averages 42\,ms per decision. The main system takeaway is that residual QBER headroom must be modeled as a routing state rather than as a post-hoc feasibility check; this makes trust placement an online network-control decision and suggests balancing cumulative noise mass rather than hop count. The main limitation is that our numerical experiments use fixed per-hop decoherence/BSM parameters, so broader distance-dependent online benchmarks remain future work.


\bibliographystyle{IEEEtran}
\bibliography{refs}

\end{document}